%% file: main.tex
\documentclass[sigplan,10pt,nonacm,balance=false]{acmart}
\usepackage{amsmath,amssymb,array}
\renewcommand\footnotetextcopyrightpermission[1]{}
\setcopyright{none}
\title{A Roofline Analysis of Communication in Distributed LLM Inference}
\author{Quanfeng Lv}
\author{He Kong}
\author{Kefan Ruan}
\author{Kai Ma}
\author{Jingguo Ge}
\author{Bowei Dai}
\renewcommand{\shortauthors}{Quanfeng Lv et al.}

\makeatletter
\renewcommand{\@mkauthors}{%
  \global\setbox\mktitle@bx=\vbox{%
    \unvbox\mktitle@bx
    \hsize=\textwidth\centering\medskip
    {\large
      Quanfeng Lv\textsuperscript{1,2,3}\quad
      He Kong\textsuperscript{4}\quad
      Kefan Ruan\textsuperscript{1,2,3}\quad
      Kai Ma\textsuperscript{1,2,3}\quad
      Jingguo Ge\textsuperscript{1,2,3,*}\quad
      Bowei Dai\textsuperscript{5,*}\par}
    \smallskip
    {\small
      \textsuperscript{1}State Key Laboratory of Cyberspace Security Defense\par
      \textsuperscript{2}Institute of Information Engineering, Chinese Academy of Sciences\par
      \textsuperscript{3}University of Chinese Academy of Sciences\qquad
      \textsuperscript{4}Peking University\par
      \textsuperscript{5}Institute of Microelectronics, Chinese Academy of Sciences\par
      \smallskip
      \href{mailto:lvquanfeng@iie.ac.cn}{lvquanfeng@iie.ac.cn}\quad
      \href{mailto:ruankefan@iie.ac.cn}{ruankefan@iie.ac.cn}\quad
      \href{mailto:makai@iie.ac.cn}{makai@iie.ac.cn}\par
      \textsuperscript{*}Corresponding authors\quad
      \href{mailto:gejingguo@iie.ac.cn}{gejingguo@iie.ac.cn}\quad
      \href{mailto:daibowei@ime.ac.cn}{daibowei@ime.ac.cn}\par}
    \medskip}}
\makeatother

\DeclareCaptionSubType{figure}

\newcommand{\beginpanelrow}{\par\noindent}
\newcommand{\panelcaption}[3]{%
  \begin{minipage}[t]{#1\linewidth}%
    \setcaptionsubtype\caption{#2}\label{panel:#3}%
  \end{minipage}}
\begin{document}
\pagestyle{plain}
\begin{abstract}
Roofline analysis guides performance optimization by identifying resource bottlenecks and quantifying optimization headroom. In distributed large language model (LLM) inference, communication constraints and dependencies can alter both attainable performance and the value of local optimizations.

We extend the classical Roofline to model computation, memory access, and network communication jointly. Our model derives resource demands from tensor partitioning, communication patterns, and data dependencies to characterize performance ceilings and bottleneck transitions.

Conventional compute-memory Rooflines can substantially overestimate optimization headroom. For Llama-8B projections, incorporating collective communication tightens performance ceilings by factors of 5.1--10.4, raising the measured fraction of the ceiling from 7--15\% to approximately 74\%. For Kimi-K3, the model shows that combining expert outputs before transmission doubles the receive-port ceiling. The measured throughput exceeds the theoretical limit for separate expert returns.

For mixture-of-experts dispatch with explicit packing and layout, we prove that stage barriers at least triple the bandwidth required to saturate the ceiling relative to full overlap under single-pass memory accounting. Replays of GLM and DeepSeek routing traces yield median factors of 5.07 and 4.56, respectively.
\end{abstract}
\begin{teaserfigure}
\centering\includegraphics[width=\textwidth]{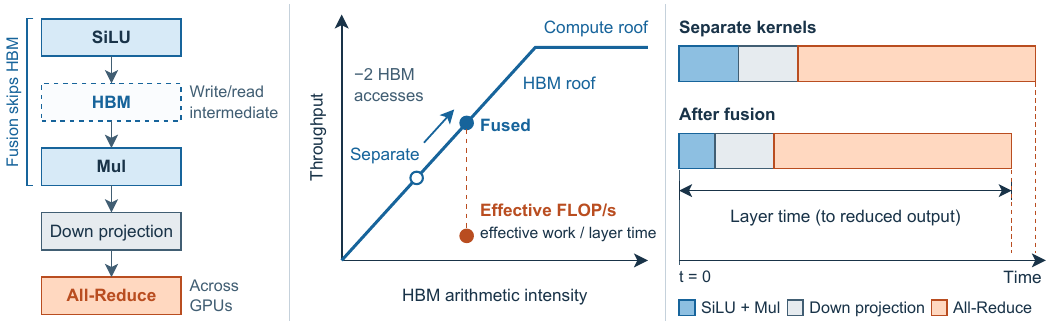}
\beginpanelrow%
\panelcaption{.276}{Tensor-parallel MLP}{mlp}%
\panelcaption{.357}{Local Roofline}{gate}%
\panelcaption{.367}{Time to the reduced output}{timeline}%
\caption{Fusion reduces memory traffic at the gate. The local Roofline uses gate execution time, whereas the orange point uses the same gate work over the interval through All-Reduce. The timelines illustrate the unchanged downstream work.}
\Description{The left panel shows SiLU, multiplication, down projection and All-Reduce. In the center the fused gate moves right on the HBM slope. The timelines on the right show the local work shrinking ahead of a long reduction. The orange point lies below the local roof.}
\label{fig:missing-network}
\end{teaserfigure}
\maketitle
\thispagestyle{plain}
\input{introduction}
\input{method}
\input{design}
\input{evaluation}

\input{discussion}
\begin{acks}
OpenAI Codex assisted with mathematical derivations, data analysis, code and figure preparation, and manuscript~\mbox{writing}.
\end{acks}
\appendix
\small
\input{proofs}
\input{measurement-notes}
\clearpage
\normalsize

\input{references}
\end{document}

%% file: introduction.tex
\section{Introduction}
Roofline analysis relates throughput to the resources an operator consumes~\cite{williams2009roofline}. When high-bandwidth memory (HBM) limits a kernel, eliminating an intermediate tensor can raise its throughput ceiling. In distributed inference, the next operator may still have to wait for a collective.

In Figure~\ref{fig:missing-network}, gate fusion eliminates a write and a read. The down projection still produces a partial tensor on each GPU. A local Roofline captures the saving at the gate but omits the All-Reduce required to deliver the reduced output.

This omission changes the apparent scope for optimization. On eight GH200 GPUs, two Llama-8B projections attain just 7--15\% of their local ceilings when timed through reduction. The same measured rates reach about 74\% of their ceilings once the analysis includes All-Reduce. Both projections transfer the same volume despite a $3.5\times$ difference in arithmetic work~\cite{bonato2026provisioning}.

The transfer itself can also be optimized. In a mixture-of-experts (MoE) layer, several experts on one GPU can share an input activation~\cite{shi2026cap,tan2026placemoe}. They can also return one weighted sum. In the balanced Kimi-K3 benchmark, combining two contributions per remote GPU doubles the receive-port ceiling. Separate returns cannot sustain the measured rate~\cite{li2026onesided}.

Communication Rooflines capture network intensity and asymmetric traffic~\cite{cardwell2019communication,cardwell2019thesis}. Phase-aware models sum resource bounds across successive stages~\cite{chan2026pkb}. Applying these models requires identifying which transfers survive an optimization and which accesses can overlap them. A shared activation can occupy several expert slots. Filling those slots consumes memory bandwidth, but if layout must wait for exchange, none of this work can hide communication.

\textbf{Our model} derives the resource demands and dependencies that determine whether an optimization raises the ceiling. We make three contributions.
\begin{itemize}
\item \textbf{Operator ceilings} (\S\ref{sec:model}). We derive per-GPU work and directional port loads from tensor shards and expert choices, including all transfers required to deliver the result.
\item \textbf{Bottleneck transitions} (\S\ref{sec:design}). We derive when transfer reuse shifts the limit to HBM. With explicit packing and layout, barriers at least triple the saturation bandwidth under single-pass memory accounting.
\item \textbf{Measurements and route replay} (\S\ref{sec:evaluation}). We test the ceilings against measured projection and combine rates. GLM and DeepSeek replays quantify how stage order shifts the bandwidth threshold at fixed traffic.
\end{itemize}

%% file: method.tex
\section{Modeling Communication in the Roofline}
\label{sec:model}

\subsection{Work and Completion}

For a GPU of compute capacity $C$ and HBM bandwidth $B_H$, the classical Roofline~\cite{williams2009roofline,ncuroof} bounds throughput by
\[
  P=F/t\le \min(C,\,B_H I_H),\qquad I_H=F/H.
\]
Here $F$ denotes useful work, $H$ denotes HBM bytes, and $t$ is the time required to produce the specified output. For a time lower bound $L$, the fraction of the ceiling attained is $(F/t)/(F/L)=L/t$. Tightening the bound increases this fraction at fixed measured throughput.

\paragraph{Output readiness.}
Comparisons start from the same inputs and end when the next operator can read an equivalent result in the required layout. A partial product, a reduced tensor and its copy in the consumer's buffer can become ready at distinct times. Figure~\ref{fig:missing-network} varies the completion event at fixed gate work. We use one GPU clock per interval.

\paragraph{Useful work.}
For matrix multiplication (GEMM), $F$ counts two FLOPs per required multiply--add. Padding and redundant computation consume capacity without increasing $F$. We use elementwise FLOPs for the gate and input tokens for communication alone. For $G$ GPUs, $T$ denotes the input token count divided by $G$.

\paragraph{Directed ports.}
A directed port $e$ is one send or receive direction of a full-duplex
interconnect port, with peak rate $R_e$ in bytes/s. All messages using
the same direction share its capacity.

\subsection{Network-Aware Roofline Formulation}
\label{sec:formulation}

For stage $j$ on GPU $g$, let $E_{gj}$ denote executed GEMM FLOPs,
$H_{gj}$ HBM bytes and $J_{gj}$ scalar operations such as reduction
adds. Their respective rates are $C_g$ (FLOP/s), $B_{H,g}$ (bytes/s)
and $S_g$ (operations/s). Operations on the same execution units
share capacity. Let $V_{ej}$ count all bytes routed through directed
port $e$, and $\tau_{ej}$ the startup time that the protocol serializes
with payload service there. Overlapping startups count once during
their common interval.

\begin{figure*}[t]
\centering\includegraphics[width=.94\textwidth]{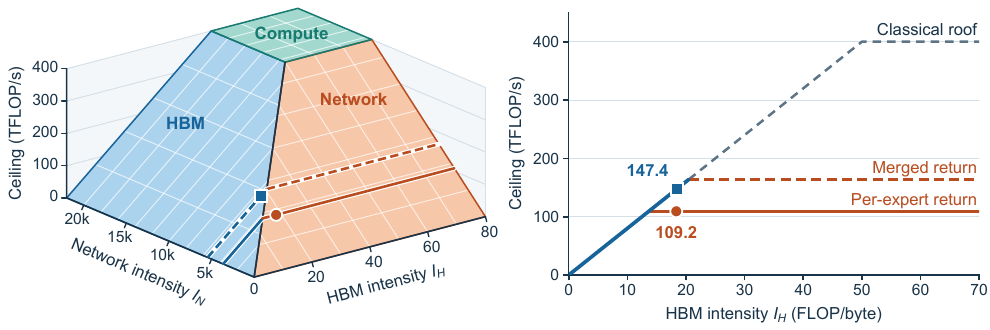}
\beginpanelrow%
\begin{minipage}{.94\linewidth}%
\panelcaption{.5}{Balanced Roofline surface}{surface}%
\panelcaption{.5}{Slices at fixed network intensity}{slices}%
\end{minipage}
\caption{On four GPUs (100 TFLOP/s, 2 TB/s HBM and 10 GB/s per direction each), merging returns for 80 tokens moves the layer from the port roof (circle) to the HBM slope (square). Both intensities are in FLOP/byte.}
\Description{The orange circle marks per-expert returns on the network face. The blue square marks the merged return on the memory face. Panel (b) shows both slices through the surface.}
\label{fig:roofline-overview}
\end{figure*}

Each resource must serve its own demand during the stage, even if
different resources work concurrently. The longest compulsory service
therefore bounds the stage duration from below, giving
\begin{equation}
\begin{aligned}
L_j=\max\big\{&\max_g E_{gj}/C_g,\ \max_g H_{gj}/B_{H,g},\\[-1pt]
               &\max_g J_{gj}/S_g,\ \max_e(\tau_{ej}+V_{ej}/R_e)\big\}.
\end{aligned}
\label{eq:phases}
\end{equation}
At peak rates, compulsory physical traffic yields a time lower bound. For paths specified in terms of buffers, we also evaluate a \emph{layout reference} in which each logical access reaches HBM once. Its ceiling is conditional on this traffic model. Replacing peak rates by independently measured rates gives an empirical roof.

\paragraph{Pooling across stages.}
The pooled bound permits all stages to overlap. It first sums the demands on \emph{each} resource over the interval, then applies Equation~\eqref{eq:phases} to those totals. In particular, with uniform HBM bandwidth the memory term is $\max_g H_g/B_H$, where $H_g=\sum_j H_{gj}$. Spare bandwidth on one GPU cannot serve another GPU's memory accesses.

\paragraph{The intensity surface.}
For homogeneous GPUs, define $E=\sum_{g,j}E_{gj}$, $H=\sum_g H_g$, and total remote payload $V$, counted once at the sender. Direction $e$ carries $V_e$ bytes. The aggregate rate for this pattern is $R_{\rm pat}=V/\max_e(V_e/R_e)$. The memory and network intensities $F/H$ and $F/V$ then give a three-resource view~\cite{cardwell2019communication,cardwell2019thesis,checconi2022ridgeline}.
\begin{equation}
 F/t\le\min\!\left\{GC\,F/E,\;GB_H\,F/H,\;R_{\rm pat}\,F/V\right\}.
 \label{eq:roof}
\end{equation}
Zero-demand terms are omitted. Equation~\eqref{eq:roof} relaxes the local constraints since $\max_g H_g\ge H/G$, and likewise for computation. The local terms coincide under balanced demand. Figure~\ref{fig:roofline-overview} uses this surface. All bottleneck tests below retain individual GPU demands, as well as any applicable scalar and startup terms.

\paragraph{Stage order.}
If a barrier separates each stage from its successor, the ordered bound is $t\ge L=\sum_j L_j$ and the ceiling is $F/L$. This follows by summing the lower bounds on disjoint intervals. With per-item release, a dependency path includes only operations forced into sequence. The larger of its duration and the pooled bound applies, since both can account for the same operations.

\paragraph{Token-level network intensity.}
For communication alone, $E=0$ and each input token counts once. Let $e$ maximize payload service time, with $V_{\rm port}=V_e$. At $T$ tokens per GPU, the network intensity $I_N^{\rm tok}=T/V_{\rm port}$ gives $T/t\le R_e I_N^{\rm tok}$ in tokens/s per GPU (Figure~\ref{fig:kimi-flow}). The group rate is $GT/t$ (Figure~\ref{fig:dispatch-overlap}).

\paragraph{From a port ceiling to a layer ceiling.}
In Figure~\ref{fig:roofline-overview}, 80 tokens on four GPUs select pairs of colocated experts
for about 1.34 GFLOP of effective work. Sixty inputs cross the network, each
as one 2048-byte vector. Returning one vector per expert sends 120
remote vectors on return. Sending one sum per pair reduces that count
to 60. The busiest direction carries one third of the total remote
bytes on either path. Network intensity rises from 3641 to 5461
FLOP/byte and the port roof from 109.2 to 163.8 TFLOP/s. Memory
intensity changes from 18.34 to 18.43 FLOP/byte, so HBM sets the
merged path's ceiling at 147.4 TFLOP/s.

\begin{table}[t]
\centering
\caption{Inputs that distinguish communication implementations.}
\label{tab:inputs}
\small
\begin{tabular}{@{}>{\raggedright\arraybackslash}p{.28\columnwidth}@{\hspace{.03\columnwidth}}>{\raggedright\arraybackslash}p{.68\columnwidth}@{}}
\toprule
Approach & Inputs and resulting distinction\\\midrule
Local Roofline & Executed operations and HBM bytes give the compute and memory limits.\\
Aggregate or equal-split network & A total volume, or a payload evenly divided among peers, represents average service. Distinct hot ports can have the same total.\\
Phase-aware Roofline & Operator cost models derive compute, HBM and communication demand for each phase. Successive phases contribute their maximum service times.\\
Our model & Token destinations determine wire copies. Buffer ownership and release events determine local demand and stage boundaries.\\
\bottomrule
\end{tabular}
\end{table}

\subsection{Mapping Inference Implementations to Resources}
\label{sec:demand-procedure}

Table~\ref{tab:inputs} distinguishes the inputs used to construct a roof. Our model derives the inputs to the standard phase maximum. With identical demands, stages, and rates, Equation~\eqref{eq:phases} agrees with our implementation of the ParallelKernelBench phase rule~\cite[Appendix~D]{chan2026pkb} in all 288 combinations of two routes, two topologies, three organizations, and 24 device permutations.

\paragraph{Dense collective operators.}
For a local $m \times k$ by $k \times n$ product, an unpadded GEMM executes $2mkn$ FLOPs. Reading both BF16 inputs once and writing one result gives $2(mk+kn+mn)$ bytes. Sharding the inner dimension produces a partial output on each GPU. The collective assigns payload and protocol bytes to port directions. Its launch and completion events delimit overlap with local work, including any copy into the consumer's buffer.

\paragraph{MoE routed operators.}
For each token owned by GPU $u$, the placement maps its selected
experts to GPUs. Let $A_{uv}$ count selected expert assignments on GPU
$v$ over these tokens and $U_{uv}$ count tokens that select at least
one expert on $v$. With $s$ bytes per input or output vector and
$u\ne v$, the dispatch and return payloads are
\begin{equation}
\begin{aligned}
 D_{uv} &\in \{sA_{uv},\,sU_{uv}\},\\
 B^{\rm expert}_{vu}&=sA_{uv},\qquad B^{\rm sum}_{vu}=sU_{uv}.
\end{aligned}
\label{eq:messages}
\end{equation}
Dispatch can send one copy per expert or share a copy across
experts on the same GPU. That GPU can return individual contributions
or one weighted sum per token~\cite{shi2026cap,luo2025occult}. The reduction must preserve the required
operand order and precision or satisfy the specified error tolerance.
Local assignments enter expert work and buffer accesses on their GPU.

Placement changes require token-level choices. Suppose GPU~0 owns two tokens and GPU~1 holds four
experts. The selections $(e_1,e_2),(e_3,e_4)$ and
$(e_1,e_3),(e_2,e_4)$ both give $A_{01}=4$ and $U_{01}=2$.
Moving $e_3,e_4$ to GPU~2 sends each token to one GPU in the first
case and to both GPUs in the second. Dispatching one copy per
destination therefore sends $2s$ or $4s$ bytes despite identical
initial peer counts.

Buffer ownership completes the mapping. A reduction before return consumes local resources on the expert GPU and replaces the corresponding reduction at the owner. A final copy consumes resources on the owner after its input becomes available. These distinctions determine which service times enter the same maximum and which must be added.

%% file: design.tex
\section{Bandwidth and Bottleneck Transitions}
\label{sec:design}

\subsection{Local Savings at Fixed Network Load}
\label{sec:local}
Fusion in Figure~\ref{fig:missing-network} reduces local traffic while keeping the collective fixed. Let $v>0$ be the bytes on the busiest direction, $R$ the rate per direction, and $\ell$ the longest local service time in the pooled bound. We assume equal port rates and zero serialized startup throughout this section. An optimization that reduces $\ell$ to $\ell'<\ell$ at fixed work and payload changes the ceiling by a factor of
\[
 \frac{\max(\ell,v/R)}{\max(\ell',v/R)}=
 \begin{cases}
  1 & R\le v/\ell,\\
  R\ell/v & v/\ell<R<v/\ell',\\
  \ell/\ell' & R\ge v/\ell'.
 \end{cases}
\]
The original implementation becomes locally limited first. The optimized implementation remains network limited until $R=v/\ell'$. For a local stage that must precede communication, an unchanged downstream cost $D$ instead gives a factor $(\ell+D)/(\ell'+D)$. The downstream cost dilutes the benefit of a local saving even when the two stages cannot overlap.

\subsection{Transfer Reuse and Directional Load}
\label{sec:reuse}

Replacing $q$ equal-width contributions per token on every remote GPU with one sum divides every return load by $q$. The receive-port ceiling rises by a factor of $q$, but another resource can limit the operator first.

In MoE dispatch, one received activation can populate several expert input slots. We consider fixed-width vectors, explicit packing of outgoing copies, one endpoint read and write per remote transfer, and a separate layout pass for all expert slots. Each logical access reaches HBM once. We compare network and memory service with computation nonlimiting.

GPU $g$ sends $X_g$ bytes, receives $Y_g$ bytes, and fills $M_g$ bytes of slots, including local assignments. Packing reads and writes $2X_g$ bytes in total, the exchange accesses $X_g+Y_g$, and layout reads and writes $2M_g$. Thus
\[
 V_p=\max_g\max(X_g,Y_g),\qquad
 H_p=\max_g(3X_g+Y_g+2M_g).
\]
The largest row or column sum of the traffic matrix determines $V_p$~\cite{lei2026fast}. A different GPU can determine $H_p$.

\paragraph{Transition under reuse.}
Equating $V_p/R$ with $H_p/B_H$ gives the pooled crossover $R_*=B_H V_p/H_p$. Below this rate the port limits throughput. Above it HBM limits throughput. With primes denoting the demands after reuse, the crossover decreases exactly when
\[
 \frac{V'_p}{V_p}<\frac{H'_p}{H_p}.
\]
Thus the fractional reduction in peak port load must exceed the fractional reduction in peak HBM traffic. A strict transition from network to HBM occurs at the installed rate precisely when $R'_*<R<R_*$. Equality denotes a tie.

\paragraph{Receive load.}
A port can transfer $RH_p/B_H$ bytes during the longest HBM service interval. An analysis of sends alone indicates an HBM limit while the full analysis indicates a network limit precisely when
\[
 \max_g X_g < RH_p/B_H < \max_g Y_g .
\]
Applying this test before and after reuse distinguishes a spurious transition from a missed one. A receiver that remains overloaded after reuse prevents the transition. A receiver overlooked before reuse can conceal the initial network limit.

In Appendix~\ref{app:fanout}, spreading experts increases traffic from 180 to 184 vectors while reducing peak return load from 40 to 24.

\begin{figure*}[t]
\centering\includegraphics[width=.94\textwidth]{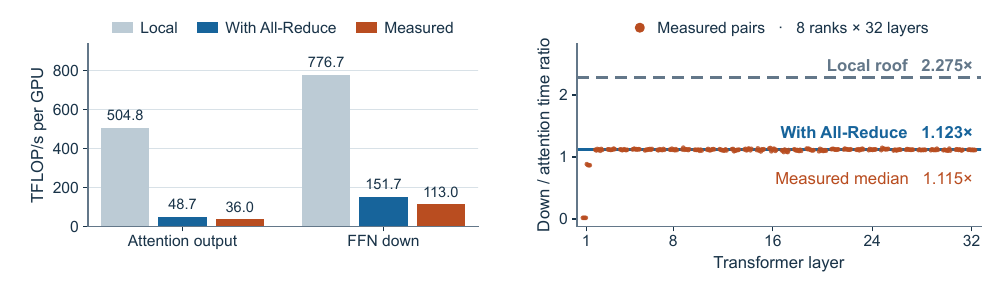}
\beginpanelrow%
\begin{minipage}{.94\linewidth}%
\panelcaption{.5}{Projection Throughput with All-Reduce}{times}%
\panelcaption{.5}{Down-to-attention time ratio}{ratios}%
\end{minipage}
\caption{Llama-8B prefill on eight GH200s~\cite{bonato2026provisioning}. Both roofs use the same projection work per GPU. Measurements extend from GEMM entry to All-Reduce completion. The 256 time ratios pair projections on the same rank and layer.}
\Description{Including All-Reduce lowers the attention ceiling to 48.7 TFLOP/s and the down ceiling to 151.7. Measured ratios cluster near the network-aware reference except on four ranks in the first layer.}

\label{fig:projection-roofs}
\end{figure*}

\subsection{Bandwidth under Stage Barriers}
\label{sec:barriers}

Even at fixed traffic, a barrier can change which resource limits throughput. Suppose all packing must finish before exchange and all exchange before layout. The port can overlap only the endpoint accesses. Let $H_x=\max_g(X_g+Y_g)$ and consider a nonempty exchange.

\noindent\textbf{Result.} \emph{Under the dispatch assumptions of Section~\ref{sec:reuse}, the bandwidth at which the ordered ceiling saturates is at least three times the pooled crossover.}

\paragraph{Derivation.}
Packing and layout contribute fixed times on either side of $\max(H_x/B_H,V_p/R)$. Hence the ordered ceiling increases with $R$ until $R_x=B_H V_p/H_x$. Each incoming copy supplies at least one slot of the same width, so $M_g\ge Y_g$. On every GPU,
\[
 H_g=3(X_g+Y_g)+2(M_g-Y_g)\ge3(X_g+Y_g).
\]
Taking maxima preserves the inequality even if different GPUs determine $H_p$ and $H_x$. It follows that
\[
 \frac{R_x}{R_*}=\frac{H_p}{H_x}\ge3 .
\]
Equality holds, for example, when every slot consumes a distinct remote copy and there are no local slots. Reuse can increase the separation because the number of slots remains fixed as endpoint traffic falls.

In the interval $R_*<R<R_x$, the pooled ceiling is flat while the ordered ceiling still increases with bandwidth. Since $V_p\le H_x\le2V_p$, the ordered threshold lies between $B_H/2$ and $B_H$. Each threshold refers to its own plateau. Fused passes or per-token release require new access counts or dependencies.

%% file: evaluation.tex
\section{Evaluation}
\label{sec:evaluation}
\subsection{Experimental Setup and Workloads}
\label{sec:eval-setup}
We use published operator timings to assess how tightly the roofs bound measured throughput and which transfer paths can sustain it. We then replay recorded expert choices to isolate the effects of traffic concentration and stage order on the bottleneck.

\noindent\textbf{GH200, two nodes.} We use Llama-8B prefill and decode on eight GPUs, each with a 25 GB/s NIC for All-Reduce~\cite{bonato2026provisioning,cscsalps,alpsnic,gh200datasheet}.

\noindent\textbf{B300, one node.} The balanced Kimi-K3 benchmark times dispatch, combine and quantization placement on eight GPUs (900 GB/s of NVLink bandwidth per GPU per direction)~\cite{nvidianvlink5,li2026onesided,hgxb300}.

\noindent\textbf{B200, one or two nodes.} Eight GPUs run DeepEP V2 normal combine and the vLLM output copy (900 GB/s of NVLink bandwidth per GPU per direction). Sixteen run hierarchical dispatch across a 400 GB/s InfiniBand cut per direction~\cite{dgxb200,collectivex,collectivex-finalize}.

\noindent\textbf{Four-GPU route replay.} Recorded GLM-5.3-Flash and DeepSeek-V4.1-Flash expert selections drive a model with 8 TB/s HBM per GPU and 900 GB/s per port direction~\cite{nvidianvlink5,servingstudio,dgxb200}.

\subsection{Tighter Ceilings for Tensor-Parallel Projections}
\label{sec:recorded}

We evaluate the local and network-aware ceilings against the same Llama-8B prefill rates. Each measurement spans GEMM entry to All-Reduce completion (Section~\ref{sec:model}).

\paragraph{Effect of the collective.}
The attention output and down projections perform 70.8 and 248 GFLOP per GPU, respectively. Both produce a 138 MB partial tensor. The local model includes the GEMM and a read and write of this tensor. Each rank also sends 34.54--34.57 MB across nodes. At 25 GB/s the transfer requires 1.38 ms, dominating the $0.069$ ms for concurrent endpoint accesses (Appendix~\ref{app:measurements}).

Figure~\ref{panel:times} shows the effect on each projection. For attention, the ceiling falls from 504.8 to 48.7 TFLOP/s per GPU, a factor of 10.4. The measured median of 36.0 TFLOP/s reaches 7.1\% of the local ceiling and 74.0\% of the revised ceiling. For the down projection, the ceiling falls from 776.7 to 151.7 TFLOP/s, a factor of 5.1. Its median of 113.0 TFLOP/s reaches 14.5\% and 74.5\%, respectively. The same collective tightens the bound more for the projection with less computation.

\begin{figure*}[t]
\centering\includegraphics[width=.94\textwidth]{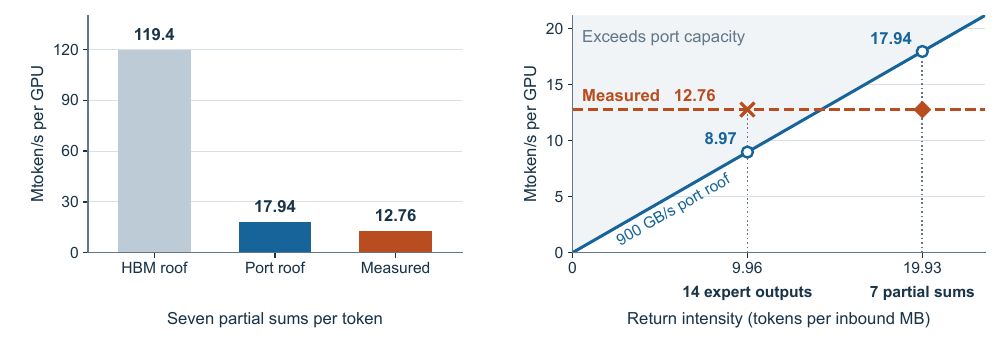}
\beginpanelrow%
\begin{minipage}{.94\linewidth}%
\panelcaption{.5}{Resource ceilings for the measured implementation}{combine-limits}%
\panelcaption{.5}{Receive-port ceiling for two return policies}{combine-policies}%
\end{minipage}
\caption{Kimi-K3 combine on eight B300s at 4096 tokens/GPU~\cite[Table A.2]{li2026onesided}. In (a) the receive port limits the seven-sum implementation. In (b) the same measured rate (dashed) exceeds the ceiling for 14 separate outputs (cross) and lies below the ceiling for seven sums (diamond).}
\Description{The HBM ceiling is 119.4 million tokens per second per GPU. The measured 12.76 exceeds the 14-vector limit of 8.97 and falls below the seven-vector limit of 17.94.}
\label{fig:kimi-flow}
\end{figure*}

\paragraph{Relative cost of the projections.}
Across 256 rank--layer pairs the median down-to-attention time ratio falls from 3.03 at GEMM completion to 1.115 after reduction (5th--95th percentiles 1.090--1.133). The local and network-aware time bounds give ratios of 2.275 and 1.123 (Figure~\ref{panel:ratios}). The latter agrees closely because the two projections attain similar fractions of their respective ceilings. All 512 measured rates lie below the network-aware ceilings. On this balanced tree, dividing traffic evenly changes each time bound by less than $1\,\mu$s.

\paragraph{Local savings at fixed network load.}
In Figure~\ref{fig:missing-network}, gate fusion removes an intermediate write and read but leaves the All-Reduce payload unchanged. The measured median is $45.68\,\mu$s for the fused gate and 2.243 ms from gate entry to reduction completion. Two gate observations fall below the single-pass HBM estimate of $45.11\,\mu$s.

Under full overlap, the port can determine the ceiling even after local traffic falls (Section~\ref{sec:local}). Across 127 decode forwards on rank~1, an on-chip handoff would eliminate an 8.52 GB round trip while retaining 4.27 GB of NIC traffic. At 200 Gb/s both pooled roofs are 89.37 TFLOP/s for prompt-derived KV lengths. The modeled gain begins near 420 Gb/s and saturates at 2.68\% near 431 Gb/s.

\subsection{Raising the Port Ceiling by Sharing Transfers}
\label{sec:kimi-a2a}
\begin{figure*}[t]
\centering\includegraphics[width=\textwidth]{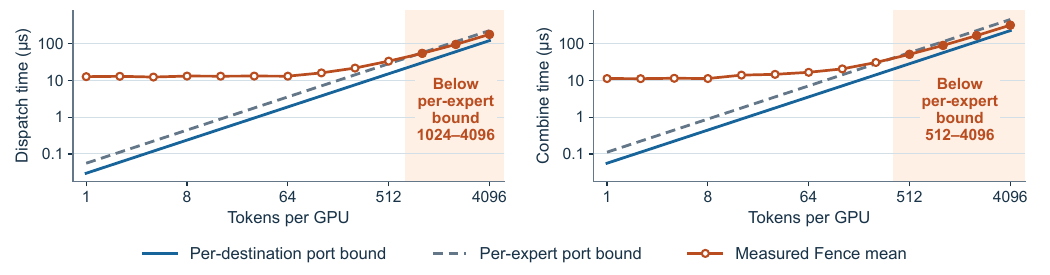}
\beginpanelrow%
\panelcaption{.5}{Dispatch to expert slots}{dispatch}%
\panelcaption{.5}{Combine at the token owner}{combine}%
\caption{Mean Fence times on eight B300s across thirteen batch sizes~\cite[Table A.2]{li2026onesided}. Shading marks batches where the measured mean falls below the minimum port time for per-expert transfers.}
\Description{Dispatch and combine times are plotted against tokens per GPU. At large batch sizes the measured means lie between the per-destination and per-expert port service times.}
\label{fig:kimi-a2a}
\end{figure*}

The Llama projections leave the collective payload fixed. In MoE combine, the location of the reduction determines how many vectors cross the receive port. In the balanced Kimi-K3 benchmark, each token selects two experts on each of eight B300s~\cite[\S5.1]{li2026onesided}. The owner can receive fourteen individual contributions or seven partial sums. At fixed BF16 width, the latter doubles network intensity and the receive-port ceiling (Section~\ref{sec:reuse}).

\paragraph{The measured implementation.}
Each GPU sums its two contributions during expert computation, before the Fence combine kernel~\cite{li2026onesided}. Across the balanced batch each GPU serves seven remote reads per owned token, reads its own partial and writes the result. Charging reads at the source gives $9\times7168$ bytes per token. At 7.7 TB/s the single-pass HBM ceiling is 119.4 million tokens/s per GPU. The receive port must deliver seven vectors at 0.9 TB/s. Its ceiling is $0.9\times10^{12}/(7\times7168)$, or 17.94 million tokens/s per GPU, a factor of 6.65 lower (Figure~\ref{panel:combine-limits}).

\paragraph{An infeasible return path.}
At 4096 tokens/GPU the measured mean of $321.1~\mu$s corresponds to 12.76 million tokens/s per GPU. This rate lies below the seven-sum ceiling but exceeds the 8.97 million ceiling for separate returns (Figure~\ref{panel:combine-policies}). Fourteen vectors would require at least $456.7~\mu$s on every receive port, so the bound also applies to the rank mean. Sustaining the measured rate would require 1.280 TB/s for fourteen vectors and 0.640 TB/s for seven.

\paragraph{Batch size and the port limit.}
Figure~\ref{fig:kimi-a2a} applies the same test to dispatch, where Fence sends one 3824-byte activation per remote GPU, including metadata. The per-expert time bound exceeds the measured mean starting at 512 tokens/GPU for combine and 1024 for dispatch. At one token/GPU each shared phase needs less than $0.06~\mu$s at peak, far below the measured 12.7 and 11.3 $\mu$s for dispatch and combine.

\begin{figure}[tb]
\centering\includegraphics[width=\columnwidth]{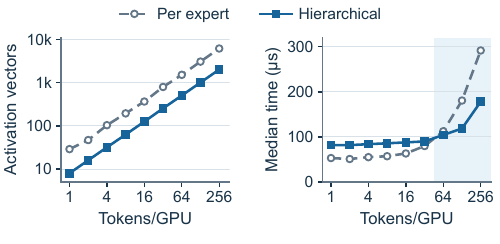}
\beginpanelrow%
\panelcaption{.5}{Traffic across the cut}{cut}%
\panelcaption{.5}{Dispatch time}{duration}%
\caption{Two-node DeepEP dispatch~\cite{collectivex}. Hierarchical dispatch sends fewer vectors across the busier direction at all nine sizes. Its median maximum rank time is lower at 64--256 tokens/GPU (shaded).}
\Description{At all nine shared decode sizes the hierarchical path sends fewer activation vectors. Per-expert dispatch has lower median time through 32 tokens per GPU.}
\label{fig:cross-node-dispatch}
\end{figure}

\paragraph{Reducing bytes per message.}
Quantization changes vector width at fixed copy count. Quantizing at the source sends 3824 bytes per destination. Quantizing at the target sends 7296 (BF16 with metadata). Both supply MXFP8 to the experts and return 7168-byte BF16 partials. The target/source port-time ratio is $(7296+7168)/(3824+7168)=1.316$. At 1024 and 4096 tokens/GPU, quantizing at the source shortens the measured round trip even after charging quantization. The measured ratios of 1.315 and 1.364 are within 4\% of the port ratio (Table~\ref{tab:kimi-quantization}). The byte ratio stays fixed as the batch shrinks. At one token both port bounds fall below $0.12\,\mu$s, yet target quantization finishes first, in 25.2 versus $26.4\,\mu$s.

\begin{figure*}[t]
\centering\includegraphics[width=\textwidth]{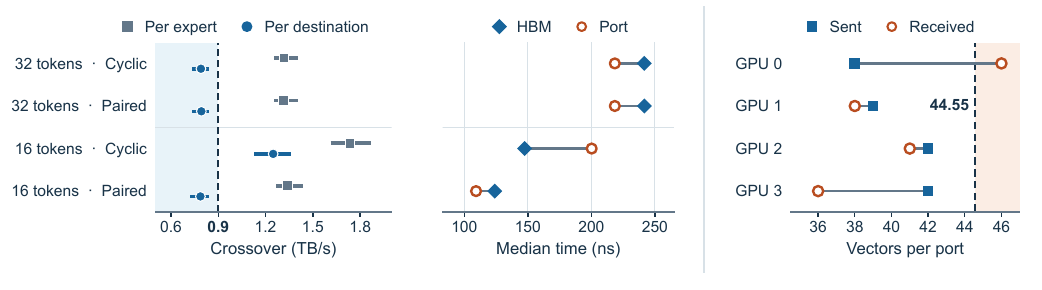}
\beginpanelrow%
\panelcaption{.4}{GLM crossover bandwidth}{crossover}%
\panelcaption{.276}{GLM service after reuse}{service}%
\panelcaption{.324}{DeepSeek port loads}{ports}%
\caption{Dispatch replay~\cite{servingstudio}. GLM crossover medians (10th--90th percentiles) below 0.9 TB/s indicate an HBM limit. The middle panel compares median service times for the same rows. In the first DeepSeek dispatch after reuse, only GPU~0 receives more than the 44.55 vectors its port can transfer during logical HBM service.}
\Description{Only cyclic GLM tails retain a port-limited median after reuse. In the DeepSeek example all GPUs send at most 42 vectors, but GPU 0 receives 46.}
\label{fig:owner-sensitivity}
\end{figure*}

\begin{table}[t]
\centering\small
\caption{Source and target quantization for Kimi-K3. Port bounds use peak bandwidth. Measured means include quantization, dispatch and combine~\cite[Table A.5]{li2026onesided}. Ratios divide target time by source time.}
\label{tab:kimi-quantization}
\setlength{\tabcolsep}{3.5pt}
\begin{tabular}{@{}r rr rr r@{}}
\toprule
& \multicolumn{2}{c}{Port bound ($\mu$s)} & \multicolumn{2}{c}{Measured ($\mu$s)} & Measured\\
\cmidrule(lr){2-3}\cmidrule(lr){4-5}
Tokens/GPU & Source & Target & Source & Target & ratio\\
\midrule
1    & 0.0855 & 0.1125 & 26.4  & 25.2  & 0.955\\
128  & 10.9   & 14.4   & 40.3  & 42.7  & 1.060\\
1024 & 87.5   & 115.2  & 149.7 & 196.8 & 1.315\\
4096 & 350.2  & 460.8  & 514.5 & 701.8 & 1.364\\
\bottomrule
\end{tabular}
\end{table}

\paragraph{Sharing a copy across a node.}
Transfer reuse also applies across nodes. Two DeepEP kernels use the same top-6 DeepSeek-V4-Pro routes~\cite{collectivex}. At 256 tokens/GPU, per-expert dispatch sends 6208 BF16 vectors of 14,336 bytes across the busier InfiniBand direction. Hierarchical dispatch forwards one copy per token to the remote node, reducing the count to 2021 and minimum service across eight 400 Gb/s rails from 222.5 to $72.4~\mu$s. Per-expert dispatch has the lower median through 32 tokens/GPU and hierarchical dispatch at 64, 128 and 256 (Figure~\ref{fig:cross-node-dispatch}). Byte savings persist at all nine sizes.

\subsection{Bottleneck Shifts Under Destination Reuse}
\label{sec:servingstudio}
The gain in the Kimi port ceiling follows directly from halving every receive load. With uneven routing, a reduction in total bytes can leave one port limiting. We replay each dispatch with one BF16 activation per remote expert and then one per distinct remote GPU. Both paths fill the same expert slots. Under full overlap, a strict switch to HBM requires the crossover to fall from above to below 0.9 TB/s (Section~\ref{sec:reuse}). We use single-pass HBM traffic throughout the replay.
\input{owners}

\subsection{Stage Order and Bandwidth Saturation}
\label{sec:order-eval}
At fixed traffic, barriers exclude packing and layout from the work that can overlap exchange. We compare the bandwidth at which each ceiling reaches its own plateau (Section~\ref{sec:barriers}).

\input{worked-example}

%% file: owners.tex
\paragraph{Request ownership.}
Each GLM wave starts with 32 requests, eight per GPU. We change only their owners, keeping wave positions, expert choices and placement fixed. Alternating short and long requests leave a 16-token tail. Cyclic ownership puts half those tokens on GPU 1 and half on GPU 3. Pairing adjacent requests leaves four per GPU (Appendix~\ref{app:measurements}).

Table~\ref{tab:owners} weights each communicating step--layer pair equally or by its active token count.

\begin{table}[t]
\centering
\caption{GLM pooled transitions at 900 GB/s using the logical HBM reference. Both mappings use the same 85,680 communicating cases. For paired 16-token tails the median tie occurs at 87.4\% of peak logical traffic. A dash denotes an empty group.}
\label{tab:owners}
\setlength{\tabcolsep}{3pt}
\begin{tabular}{@{}llrrr@{}}
\toprule Owner rule & Active & Switches / cases & Case \% & Token \%\\
\midrule
Cyclic & All & 42,676/85,680 & 49.81 & 66.49\\
       & Four & 42,671/42,672 & 99.998 & 99.998\\
       & Two & 5/43,008 & 0.012 & 0.012\\
Paired & All & 85,668/85,680 & 99.986 & 99.990\\
       & Four & 85,668/85,680 & 99.986 & 99.990\\
       & Fewer & 0/0 & --- & ---\\
\bottomrule
\end{tabular}
\end{table}

With cyclic ownership, reuse shifts the bottleneck to HBM in just 5 of the 43,008 tail cases. Pairing raises that count to 42,997. The two rules yield equal counts on full 32-token steps.

Panels~\ref{panel:crossover} and~\ref{panel:service} explain the difference. After reuse, pairing reduces the median tail demand at the busiest port from 22 to 12 vectors and at the most heavily loaded memory interface from 144 to 121 vector transfers. Port service falls from about 200 to 109 ns and HBM service from about 147 to 124 ns. The median pooled crossover falls from 1.248 to 0.787 TB/s, below the 0.9 TB/s port rate. 

Pairing also raises the pooled ceiling even if caching changes the bottleneck. In every tail, the larger of the paired port and logical HBM times is at most 0.889 times the cyclic port time. This advantage holds as long as each paired GPU's DRAM traffic stays within its logical count.

\begin{figure*}[t]
\centering\includegraphics[width=.94\textwidth]{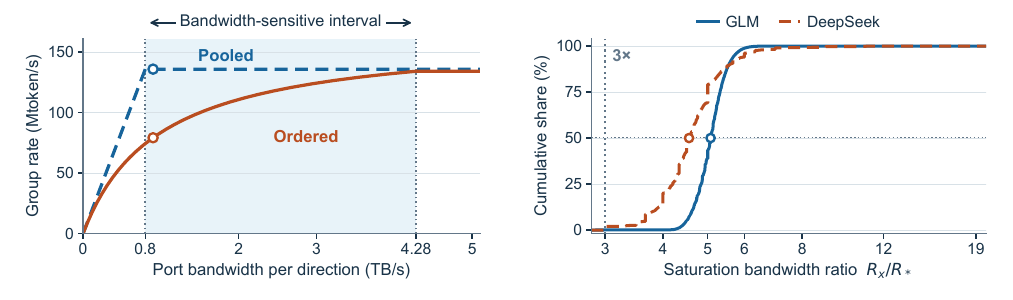}
\beginpanelrow%
\begin{minipage}{.94\linewidth}%
\panelcaption{.5}{First GLM dispatch, 32 tokens}{stage-example}%
\panelcaption{.5}{All communicating dispatches}{stage-ratio}%
\end{minipage}
\caption{Bandwidth required to saturate the dispatch ceiling after destination reuse. In (a), circles mark the two ceilings at 0.9 TB/s. Shading spans the rates at which only the ordered ceiling increases. In (b), each step and layer contributes one ratio of ordered to pooled saturation bandwidth. Circles mark medians.}
\Description{For the first GLM dispatch, the pooled ceiling flattens at 0.800 TB/s and the ordered ceiling at 4.279 TB/s. The cumulative distributions have medians 5.07 for GLM and 4.56 for DeepSeek.}
\label{fig:dispatch-overlap}
\end{figure*}

\paragraph{Limits of sender-only accounting.}
Table~\ref{tab:directions} compares simplified port estimates with the full directional calculation at fixed per-GPU HBM demand. \emph{Equal} divides total remote bytes by four. \emph{Active} divides by the number of GPUs that own at least one token in the step. \emph{Max send} uses the largest send volume.

\begin{table}[t]
\centering\small
\caption{Disagreements with the two-direction roof on a switch from port to HBM. Each case is a communicating step--layer pair. The last row is a subset of the preceding row.}
\label{tab:directions}
\setlength{\tabcolsep}{3pt}
\begin{tabular}{@{}lrrrr@{}}
\toprule
 & & \multicolumn{3}{c}{Switch disagreements}\\
\cmidrule(l){3-5}
Replay & Cases & Equal & Active & Max send\\
\midrule
GLM cyclic & 85,680 & 2,528 & 11 & 0\\
GLM paired & 85,680 & 43 & 43 & 4\\
DeepSeek & 655,251 & 239,140 & 245,289 & 8,773\\
\quad Four owners & 195,240 & 141,721 & 141,721 & 8,208\\
\bottomrule
\end{tabular}
\end{table}

In cyclic GLM, 2,527 of 2,528 disagreements occur in the tail, where two GPUs still own tokens. Dividing by the active count leaves 11 disagreements. The busiest sender reproduces every switch decision at this bandwidth.

DeepSeek gives a counterexample even with all four owners active. In the first dispatch (Figure~\ref{panel:ports}), reuse cuts the largest send count from 76 to 42 vectors. The largest logical HBM demand is 396 vector transfers. During that time a port can move $396(0.9/8)=44.55$ vectors. No sender exceeds this capacity, but GPU~0 receives 46 vectors. Accounting for this receiver raises the crossover from 0.848 to 0.929 TB/s. At 0.900 TB/s, reducing HBM traffic alone cannot lift this roof.

Across DeepSeek, reuse shifts 72,098 of 655,251 cases (11.0\%) to HBM. Among the four-owner cases, counting both directions gives 54,628 switches. Sends alone add 7,927 switches and miss 281. In these 8,208 disagreements, ignoring receives raises the estimated post-reuse ceiling by a median 4.07\% and by at least 10\% in 717 cases.

\paragraph{Memory imbalance.}
At fixed peak port load, replacing peak HBM traffic by its mean changes the post-reuse limit from HBM to network in 3604 cyclic GLM and 72,428 DeepSeek cases. Averaging hides the cost of filling many slots on one GPU.

\paragraph{Sensitivity to the bandwidth ratio.}
At fractions $\eta_R,\eta_H$ of peak bandwidth, HBM limits the pooled roof when $H_p/(\eta_H B_H)>V_p/(\eta_R R)$, or $R_*<(\eta_R/\eta_H)R$. For the first DeepSeek dispatch, the send and receive counts straddle the port budget when $42 < 44.55(\eta_R/\eta_H) < 46$. Of the 8,208 cases above, 850 retain the same strict disagreement throughout a $\pm5\%$ range around unity (Appendix~\ref{app:measurements}).

%% file: worked-example.tex
\paragraph{Variation across routes.}
With cyclic ownership and destination reuse, the ratio $R_x/R_*$ has median 5.07 across 85,680 GLM dispatches and 4.56 across 655,251 DeepSeek dispatches (Figure~\ref{panel:stage-ratio}). The middle 80\% span 4.61--5.55 for GLM and 3.80--5.57 for DeepSeek. The DeepSeek minimum attains the factor of three in Section~\ref{sec:barriers}.

\paragraph{One dispatch, two bandwidth thresholds.}
The first GLM dispatch illustrates why the thresholds differ (Figure~\ref{panel:stage-example}).
\label{sec:stage-roof}
The batch has 32 tokens at step zero of the first wave, in the first routed layer (model layer~3). GPU $i\bmod 4$ owns request $i$, and GPU $d$ holds the 72 experts from $72d$ through $72d+71$. GPU~0's first token selects experts $(11,186,92,244,6,170,178,199)$. GPU~2 receives one activation for four slots, GPU~0 fills two local slots, and GPUs~1 and~3 each receive one activation.

The loop expresses $X$, $Y$ and $M$ in vector units. It counts every expert slot but sends one copy per distinct remote destination.
\begin{quote}\noindent\begin{minipage}{\linewidth}\small
\textbf{Initialize} $X,Y,M$ to zero.\\
\textbf{For each} token with owner $o$ and selected experts $E$:\\
\hspace*{1em}$D\gets\emptyset$\\
\hspace*{1em}\textbf{For each} $e\in E$:\\
\hspace*{2em}$d\gets\lfloor e/72\rfloor$; increment $M_d$\\
\hspace*{2em}\textbf{If} $d\ne o$, insert $d$ into $D$\\
\hspace*{1em}\textbf{For each} $d\in D$: increment the owner's $X_o$ and the receiver's $Y_d$.
\end{minipage}
\end{quote}

\begin{table}[tb]
\centering
\caption{First GLM dispatch under destination reuse. One unit is one
8192-byte activation. The last column sums logical memory accesses on
the indicated GPU.}
\label{tab:glm-counts}
\setlength{\tabcolsep}{4pt}
\begin{tabular}{@{}crrrr@{}}
\toprule
GPU & Sent $X_g$ & Received $Y_g$ & Slots $M_g$ & $3X_g+Y_g+2M_g$\\
\midrule
0 & 21 & 19 & 51 & 184\\
1 & 21 & 18 & 58 & 197\\
2 & 20 & 23 & 73 & 229\\
3 & 20 & 22 & 74 & 230\\
\bottomrule
\end{tabular}
\end{table}

For the $32\times8=256$ expert assignments in Table~\ref{tab:glm-counts}, destination reuse sends $82s=671{,}744$ B with $s=8192$ B per vector. GPU~2 receives the most, $23s=188{,}416$ B. Packing uses $2X_g$ accesses, exchange reads $X_g$ and writes $Y_g$, and layout uses $2M_g$ accesses including local slots.

\emph{Pooled ceiling.} GPU~3 has the largest HBM demand, $230s=1{,}884{,}160$ B. At 8000 GB/s this takes $230s/8000=235.520$ ns (one GB/s equals one B/ns). The port needs $23s/900=209.351$ ns at 900 GB/s. The group ceiling is 135.9 million tokens/s. Per-expert dispatch sends 178 vectors (1.458 MB) in total. GPU~2 receives 55 vectors (450,560 B), limiting the group to 63.9 million tokens/s (Appendix~\ref{app:measurements}). With reuse, HBM takes longer if at least $1{,}674{,}809$ B reach one GPU's HBM.

\emph{Ordered ceiling.} Barriers separate packing, exchange and layout, with peak logical demands of $42s$, $43s$ and $148s$. Packing takes $42s/8000=43.008$ ns at peak. Exchange requires $\max(43s/8000,\allowbreak 23s/900)\allowbreak=209.351$ ns. Layout requires $148s/8000=151.552$ ns. The total is 403.911 ns, or 79.2 million tokens/s through expert-input readiness. For the same 32 tokens, payload and endpoint, the crossovers are $8(23/230)=0.800$ TB/s (pooled) and $8(23/43)=4.279$~TB/s (exchange). At 0.9 TB/s the pooled roof is already flat. The exchange still takes longer than its own memory accesses, so a faster port raises the ordered ceiling until 4.279 TB/s.

\paragraph{Implications for bandwidth provisioning.}
At 0.9 TB/s, the pooled ceiling is HBM-limited in 42,676 GLM and 72,444 DeepSeek dispatches after reuse. Of the latter, 346 were already HBM-limited before reuse. Every ordered exchange remains port-limited. The difference follows from $H_x\le2V_p$, which gives $R_x\ge B_H/2=4$ TB/s. In these cases a faster port raises the ordered ceiling while the pooled ceiling remains flat.

%% file: discussion.tex
\section{Discussion and Limitations}
\label{sec:discussion}

\paragraph{Release order in measured operators.}
On eight B200s, vLLM waits for DeepEP V2 combine to finish before copying the result into the layer output~\cite{collectivex-finalize}. At 4096 prefill tokens/GPU, route replay gives 253.6 and $254.5~\mu$s on the busiest receive and send ports. The copy raises the HBM reference from 105.1 to $119.8~\mu$s, leaving the pooled ceiling unchanged. The last receiver still has to read and write 117.4 MB (112 MiB) in a separate stage, or $14.7~\mu$s at peak (Appendix~\ref{app:measurements}).

Paired timings~\cite{collectivex-finalize} show increases of 4--5\% for prefill combine, 1.3--2.4\% for the dispatch--combine period and 4--13\% for decode combine. At one to eight decode tokens/GPU the nominal copy takes under $0.03~\mu$s. The timings also include issue and dependency costs.

\paragraph{Latency and synchronization.}
Kimi-K3 phases take 11--13~$\mu$s at 1--8 tokens/GPU (Figure~\ref{fig:kimi-a2a}). Both protocols return seven partials. Sentinel pushes as producers finish. Fence waits for all peers before pulling. Sentinel has lower mean round-trip time through 256 tokens/GPU. Fence leads from 512 for the round trip and from 1024 for the full layer~\cite[Tables A.2 and A.4]{li2026onesided}. Their identical port ceilings leave this ordering unresolved. A short-message sweep with ready inputs could separate startup $\tau_{ej}$ from peer readiness.

\paragraph{Scope of the bound.}
The 74\% ceiling fraction describes median Llama prefill projections. The first attention window on one node lasts 260 ms. Rank-1 decode achieves 4.97 TFLOP/s against a pooled ceiling of 89.37 TFLOP/s. Identifying the cause of these gaps requires timing launch and synchronization separately. When a collective and GEMM share SMs and HBM, their combined traffic enters Equation~\eqref{eq:phases}. Empirical roofs require co-run rates at the intended SM allocation.

\paragraph{Shared links.}
A fabric cut contributes its directional service time to the stage maximum, as in Figure~\ref{fig:cross-node-dispatch}. A barrier before local distribution separates the two stage bounds.

\section{Related Work}
Communication Rooflines relate performance to work per network byte~\cite{cardwell2019communication} and accommodate asymmetric transfers and collective stages~\cite{cardwell2019thesis}. Ridgeline displays compute, memory and network limits jointly~\cite{checconi2022ridgeline}. Liu et al.~\cite{liu2026afd} bound utilization when attention and feed-forward layers run on separate devices.

ParallelKernelBench sums the maximum resource times of successive phases~\cite[Appendix~D]{chan2026pkb}. TileSight derives transfers from tensor placement and identifies the busiest link per stage~\cite{mo2026tilesight}. Our model uses the same phase rule as ParallelKernelBench. Its inputs follow from the copies shared by selected experts and the buffer dependencies that determine which accesses overlap each transfer (Section~\ref{sec:model}).

GenZ and LLMCompass analyze distributed inference hardware~\cite{bambhaniya2025genz,zhang2024llmcompass}. GenZ can invoke ASTRA-sim to model network topology. Its scalar all-to-all helper divides each rank's volume evenly among peers~\cite{genzcode}. This interface maps exchanges with identical send totals but different receive peaks to the same input.

CAP exploits expert coactivation~\cite{shi2026cap}, PlaceMoE distinguishes shared transfers from assignments~\cite{tan2026placemoe}, and DeepEP supports alternative reductions~\cite{deepep}. Lina balances inference transfers~\cite{lina}. COMET and MegaScale-Infer overlap transfers with expert computation~\cite{zhang2025comet,megascale2025}. OverlapAdvisor models overlap granularity and peak receive load~\cite{ding2026overlap}. Section~\ref{sec:design} relates that load to the memory service available during exchange.

\section{Conclusion}
Our model relates the scope for optimization to the communication required to deliver an operator's output. On Llama-8B, including All-Reduce tightens the projection ceilings by factors of 5.1--10.4. The same measured rates reach about 74\% of the revised ceilings. In Kimi-K3, combining contributions before transmission doubles the receive-port ceiling, making the observed rate feasible in bandwidth terms.

Once the transfer volume is fixed, the remaining value of bandwidth depends on which memory accesses can overlap the exchange. For dispatch with explicit packing and layout, barriers at least triple the saturation bandwidth under single-pass memory accounting. The median ratios on GLM and DeepSeek routes are 5.07 and 4.56. A faster port can therefore raise the ceiling even when total memory service takes longer than the transfer.

%% file: proofs.tex
\section{Placement and Stage Order for Balanced Expert Groups}
\label{app:fanout}
\label{app:demands}

\paragraph{Placements and feasible port loads.}
There are $G\ge q+1$ GPUs and $G$ groups of $q\ge2$ equal-sized
experts. Each token selects an entire group. Entry $W_{ug}$ counts
tokens from owner $u$ selecting group $g$. Every row and column sums
to $n>0$. P places group $g$ on GPU $g$. Q places its experts on
GPUs $g,\ldots,g+q-1$ modulo $G$. Both send one activation per
destination and return each expert's weighted contribution. P-merged
uses P's placement and returns one ordered sum per token.

For each owner and GPU, $A$ counts assignments and $U$ counts
tokens that visit that GPU. Under P, $A=qW$ and $U=W$. Under Q,
$A_{uv}=U_{uv}=\sum_{i=0}^{q-1} W_{u,v-i}$. Let $d_g=W_{gg}$
and $c_g=\sum_{i=0}^{q-1}W_{g,g-i}$. Balance gives equal sends and
receives on GPU $g$, with $n-d_g$ remote dispatch vectors under P
and $qn-c_g$ under Q. Their maxima are $a=n-\min_g d_g$ and
$b=qn-\min_g c_g$. Return peaks are $qa$ for P, $b$ for Q and $a$
for P-merged. Since $0\le d_g\le c_g\le n$,
\[
0\le a\le n,\qquad (q-1)n\le b\le(q-1)n+a.
\]
Every integer pair in this range occurs. In row $g$, assign
$n-a$, $(q-1)n+a-b$ and $b-(q-1)n$ to the distinct columns
$g,g-1,g-q$ modulo $G$. Every row and column sums to $n$, with the
required diagonal and local counts.

\paragraph{Costs and output contract.}
GPUs have identical local rates, HBM bandwidth $B_H$, independent
full-duplex ports of rate $R$ per direction and zero startup.
Each buffer pass crosses HBM. Write $s$ for vector bytes and
$h=ns/B_H$. Each owner reads an activation and writes a source slot
for each of its $qn$ assignments ($2qh$). P and P-merged exchange
one representative among the identical slots of a group, which its
experts read in their GEMMs. Q exchanges all $q$ slots. Reading each
source and writing each destination,
including local copies, costs $2h$ per GPU under colocation and
$2qh$ under spreading. Return endpoints cost $2qh$ for individual
outputs and $2h$ for sums.

Fixed slots identify tokens and routing weights are replicated before dispatch. With vector width $d$ and hidden width $m$, each GPU
executes $4qndm$ expert GEMM FLOPs, reads $qn$ routing weights and
performs $qnd$ scaling multiplies before publishing its contributions.
P and Q reduce at the owner after return. P-merged reduces before
return on the group GPU, preserving operand order, precision and
the representation of intermediate and returned values. Each GPU
reduces $n$ groups with $(q-1)nd$ adds and $3(q-1)ns$ HBM bytes
(two reads and one write per addition). The separate expert and
reduction stages thus have common total service $K$. A shared cost
inside a transfer stage stays inside that stage's maximum.

\paragraph{Pooled packing and exchange.}
With a separate return stage, put $x=as/R$ and $y=bs/R$. The
time bounds are
\begin{equation}
\begin{aligned}
L_P&=K+\max\{2(q+1)h,x\}+\max\{2qh,qx\},\\
L_Q&=K+\max\{4qh,y\}+\max\{2qh,y\},\\
L_{P_m}&=K+\max\{2(q+1)h,x\}+\max\{2h,x\}.
\end{aligned}
\label{eq:family}
\end{equation}
All three have equal effective work. Since $a\le b$, P-merged uses at
most the port and HBM service of either alternative in each transfer
stage. Its ceiling is therefore at least as high when the consumer
accepts the sum. A reducer requiring a separately addressable weighted
vector per expert admits P and Q.

Balance matters for this dominance. If four owners each route 20 tokens
to the same expert pair on GPU~0, moving the reductions from the
owners to GPU~0 raises the peak from 20 to 80 sums. For 1024-element
BF16 vectors, 50~Gadds/s, 2~TB/s HBM and 200~GB/s per port
direction, the extra reduction service is $1.23\,\mu\mathrm{s}$.
Halving the return payload saves $0.61\,\mu\mathrm{s}$, so the time
bound rises by about $0.61\,\mu\mathrm{s}$.

\paragraph{Conditions for a higher Q ceiling.}
For $a>0$, set $\kappa=b/a$ and $z=Rh/(as)$. Multiplying $L_P-L_Q$
in Equation~\eqref{eq:family} by $R/(as)$ gives
\begin{align*}
g_q(z)={}&\max\{2(q+1)z,1\}+\max\{2qz,q\}\\
         &-\max\{4qz,\kappa\}-\max\{2qz,\kappa\}.
\end{align*}
This difference decreases weakly with $\kappa$. It is affine between
the sorted breakpoints $0$, $1/[2(q+1)]$, $1/2$, $\kappa/(4q)$ and
$\kappa/(2q)$, then has slope $2-2q<0$. Evaluating the breakpoints
for $(q,\kappa)=(2,8/5)$ and $(3,9/4)$ gives maxima of zero at
$z=1/5$ and $3/16$, respectively. At either maximum, decreasing
$\kappa$ through the threshold strictly increases the last term.
Thus some positive $R$ favors Q exactly when $5b<8a$ for $q=2$
or $4b<9a$ for $q=3$. For $q\ge4$, even the smallest feasible
$\kappa=q-1$ gives maximum $2-q/2-1/(2q)<0$ at $z=(q-1)/(4q)$.

\paragraph{Pack-before-exchange barrier.}
Separating the same $2qh$ packing service from exchange and setting
$u=as/(Rh)$ gives
\begin{equation}
\begin{aligned}
(L^{\rm serial}_P-K-2qh)/h&=(q+1)\max(2,u),\\
(L^{\rm serial}_Q-K-2qh)/h&=2\max(2q,\kappa u).
\end{aligned}
\label{eq:serial-family}
\end{equation}
Packing received activations after a bulk exchange yields the same
sum because each destination also packs $qn$ assignments. For
$u\le2$, Q's right-hand side is at least $4q>2(q+1)$. For $u>2$,
Q has a higher ceiling precisely when both $4q$ and $2\kappa u$ fall below $(q+1)u$,
or $u>u_*=4q/(q+1)$ and $\kappa<\kappa_*=(q+1)/2$. Since
$\kappa\ge q-1$, only $q=2$ with $2b<3a$ permits a strict advantage.
The bounds tie at $u=u_*$ with $\kappa\le\kappa_*$ or at
$\kappa=\kappa_*$ with $u\ge u_*$. For $a=0$, P's transfers cost
$(4q+2)h$ under either policy, strictly below Q's cost of at least
$6qh$ at every finite positive $R$.

For $q=3$, $G=4$, let each owner route nine tokens to the preceding
group and one to the group three positions back. Then $n=a=10$ and
$b=21$. At $R=7B_H/40$, Equation~\eqref{eq:family} gives P and Q
transfer bounds of $(176/7)h$ and $(168/7)h$. Port service covers
all $6h$ of packing in Q's pooled dispatch. The barrier exposes that
cost, reversing the order to $(202/7)h$ and $(210/7)h$ in
Equation~\eqref{eq:serial-family}.

\paragraph{Two-expert execution check.}
For $G=4$, $q=2$ and $n=20$, take the rows of $W$ to be
$(0,4,0,16)$, $(12,8,0,0)$, $(4,8,8,0)$ and $(4,0,12,4)$.
The 80 tokens use $d=1024$, $m=2048$ and 2048-byte BF16 vectors.
Each modeled GPU has 100~TFLOP/s for GEMMs, 2~TB/s for HBM and
50~Gadds/s for ordered sums. Each input can be packed on arrival.
Barriers separate dispatch, expert work, return and owner reduction.
The expert epilogue reads and writes the output with the routing
scalar available and unconstrained pointwise arithmetic.

At $R=2$~GB/s, P sends 60 remote vectors in dispatch and 120 on
return (180 total). Q sends 92 in each stage (184 total). Charging
each stage's bytes to four pooled ports gives $55.37\,\mu\mathrm{s}$
for P and $56.39\,\mu\mathrm{s}$ for Q. The busiest direction carries
20 then 40 vectors for P and 24 in both stages for Q. Directed lower
bounds are $70.73\,\mu\mathrm{s}$ for P and $58.44\,\mu\mathrm{s}$
for Q. A CPU checker verifies durations, dependencies, resources, buffers and sum order for a Q execution finishing in $60.33\,\mu\mathrm{s}$, below
P's lower bound. At $R=50$~GB/s, the intervals from lower bound to
feasible time are $11.75$--$12.60\,\mu\mathrm{s}$ for P and
$11.26$--$12.16\,\mu\mathrm{s}$ for Q. Their overlap leaves the
ordering open.

%% file: measurement-notes.tex
\section{Workload Traces and Measurement Details}
\label{app:measurements}
\paragraph{Llama projections.}
Each four-rank report records 65 BF16 All-Reduces per rank for embedding and alternating attention and down projections. We match streams, launch correlations, payloads and GPU timestamps. On each cross-host tree edge the child sends the channel payload during reduction and the parent during broadcast. Both GEMMs have $m=16876$, $n=4096$ and $k=512$ or 1792. With $C=990$ TFLOP/s~\cite{gh200datasheet}, $B_H=4.022784$ TB/s~\cite{bonato2026provisioning}, $D=2mn$ and $g=\max\{2mkn/C,2(mk+kn+mn)/B_H\}$, the local time is $g+2D/B_H$. Outgoing payload $v$ gives $g+\max(2D/B_H,v/R)$.

Median times are 1.965 and 2.192 ms. The paired ratio of ceiling fractions has median 1.007. In layer one on ranks 0--3, All-Reduce occupies 258 of 260 ms in the attention window. Ratios span 1.077--1.149 in layers 2--32. Across all 32 layers the ratios of summed times are 0.225--0.227 on ranks 0--3 and 1.094--1.098 on ranks 4--7.

\paragraph{Kimi routing and timing.}
Li et al.~\cite[Alg.~1, \S5.1, App.~B]{li2026onesided} average first-to-last-kernel CUPTI intervals over eight ranks and 100 graph iterations after ten warm-ups, flushing L2 each iteration. Each Fence combine block waits for all peer flags and executes an acquire fence before pulling. Each rank transfers $7Ts$ bytes per direction, with $s=3824$ B for dispatch and 7168 B for combine. Per-expert dispatch needs 3584 B per copy before metadata. The port times at 4096 tokens/GPU are 121.8 and 228.4 $\mu$s against means of 180.1 and 321.1 $\mu$s. Reading one slot and writing eight or vice versa costs $9Ts$ bytes, or 18.3 and 34.3 $\mu$s at 7.7 TB/s~\cite{hgxb300}.

Table A.2 in Li et al.~\cite{li2026onesided} sums dispatch and combine with prequantized inputs. Table A.5 includes quantization in the last two rows per model. Table A.4 allows overlap across adjacent kernels. At 512 tokens/GPU the full layer takes 515.3 $\mu$s for Sentinel and 515.6 $\mu$s for Fence.

\paragraph{B200 DeepEP.}
The top-6 generator with 48 experts/GPU and seed 67~\cite{collectivex-finalize} reproduces the published payload~\cite{collectivex}. Peak receive and send counts are 15,920 and 15,978 partials of 14,336 B. Each partial, including local ones, incurs a producer read, slot write and reduction read. Each owner writes 4096 rows. Paired timings~\cite{collectivex-finalize} cover batch sizes without per-token identifiers. In Figure~\ref{fig:cross-node-dispatch}, the unknown start skew across ranks precludes comparing the longest local duration directly with the global cut bound.

\paragraph{GLM and DeepSeek routes.}
The September 24 traces \texttt{balanced\_c32} and \texttt{diverse\_100}~\cite{servingstudio} supply 48,896 tokens across 42 routed layers and 135,144 across 40, respectively. Waves hold up to 32 and 64 requests. Each unfinished request advances one token per step. Cyclic ownership maps request $i$ to $i\bmod 4$. GLM alternates between 127 and 255 decode steps. Paired ownership maps $i$ to $\lfloor i/2\rfloor\bmod 4$. GPUs hold consecutive blocks of 72 and 96 experts in GLM and DeepSeek, with BF16 widths of 4096 and 5120 elements. We exclude the diagonal of Equation~\eqref{eq:messages} from wire bytes, retain local slots and cross-multiply to preserve ties. Figure~\ref{panel:stage-ratio} excludes 29 all-local DeepSeek cases.

The first GLM batch initially sends $(48,45,46,39)$ vectors and receives $(35,39,55,49)$. On GPU~2, 339 logical transfers take 347.136 ns. Port service takes 500.622 ns.

In the first DeepSeek dispatch the four GPUs send 73, 70, 76 and 70 vectors and receive 95, 61, 68 and 65. Reuse reduces the receive counts to 46, 38, 41 and 36. Peak memory demand falls from 550 to 396 vector accesses. With four owners, median peak port and memory savings are 48.3\% and 25.4\%. The median crossover falls from 1.415 to 0.970 TB/s.

\paragraph{Sensitivity.}
The physical bytes needed to tie port service are $B_H V_p/R$. As a fraction of peak logical traffic the GLM tail medians are 139\% cyclic and 87.4\% paired (10th--90th percentiles 125--151\% and 80--94\%). The paired median becomes port-limited below $\eta_R/\eta_H=0.787/0.900\approx0.874$.

For DeepSeek with four owners, the port budget is linear in the efficiency ratio. Testing excess at the largest budget and slack at the smallest gives 788 persistent extra switches and 62 missed switches at $\pm5\%$. The totals at $\pm1\%$, $\pm2\%$ and $\pm10\%$ are 6,482, 4,509 and 28.

%% file: main.bbl
\begin{thebibliography}{99}
\bibitem{williams2009roofline} Samuel Williams, Andrew Waterman, and David Patterson. \href{https://doi.org/10.1145/1498765.1498785}{\emph{Roofline: An Insightful Visual Performance Model for Multicore Architectures}}. Communications of the ACM 52(4), 65--76, 2009.
\bibitem{cardwell2019communication} David Cardwell and Fengguang Song. \href{https://doi.org/10.1145/3293320.3293321}{\emph{An Extended Roofline Model with Communication-Awareness for Distributed-Memory HPC Systems}}. HPC Asia, 26--35, 2019.
\bibitem{cardwell2019thesis} David Cardwell. \href{https://docs.lib.purdue.edu/dissertations/AAI30502862/}{\emph{Performance Models for Distributed-Memory HPC Systems and Deep Neural Networks}}. M.S. thesis, Purdue University, 2019. \href{https://scholarworks.indianapolis.iu.edu/bitstreams/a98f5456-b00f-4766-af36-75031464462f/download}{Chapter 2}.
\bibitem{chan2026pkb} Willy Chan, Nathan Paek, Simon Guo, Simran Arora, and Daniel Y. Fu. \emph{ParallelKernelBench: Can LLMs Write Fast Multi-GPU Kernels?} \href{https://neurips.cc/virtual/2026/loc/sydney/poster/139064}{NeurIPS 2026 poster}. \href{https://pdfs.assets.alphaxiv.org/2606.parallel-kernel-benchv2.pdf}{Manuscript v2, June 22, 2026, App.~D}.
\bibitem{bambhaniya2025genz} Abhimanyu Rajeshkumar Bambhaniya, Ritik Raj, Geonhwa Jeong, Souvik Kundu, Sudarshan Srinivasan, Suvinay Subramanian, Midhilesh Elavazhagan, Madhu Kumar, and Tushar Krishna. \emph{Demystifying AI Platform Design for Distributed Inference of Next-Generation LLM Models}. \href{https://arxiv.org/abs/2406.01698v3}{arXiv:2406.01698v3}, 2025.
\bibitem{zhang2024llmcompass} Hengrui Zhang, August Ning, Rohan Baskar Prabhakar, and David Wentzlaff. \href{https://doi.org/10.1109/ISCA59077.2024.00082}{\emph{LLMCompass: Enabling Efficient Hardware Design for Large Language Model Inference}}. ISCA, 1080--1096, 2024. \href{https://github.com/PrincetonUniversity/LLMCompass}{Code}.
\bibitem{shi2026cap} Xiao Shi, Yingying Sun, Jiangsu Du, Zhiguang Chen, and Yutong Lu. \emph{Communication-Aware Placement and Pruning for Efficient Mixture-of-Experts Inference}. \href{https://arxiv.org/abs/2607.05116v1}{arXiv:2607.05116v1}, 2026.
\bibitem{zhang2025comet} Shulai Zhang, Ningxin Zheng, Haibin Lin, Ziheng Jiang, Wenlei Bao, Chengquan Jiang, Qi Hou, Weihao Cui, Size Zheng, Li-Wen Chang, Quan Chen, and Xin Liu. \href{https://proceedings.mlsys.org/paper_files/paper/2025/hash/e27ea0cd50b798ff8942caf9203f0992-Abstract-Conference.html}{\emph{COMET: Fine-grained Computation-communication Overlapping for Mixture-of-Experts}}. Proceedings of Machine Learning and Systems 7, 2025.
\bibitem{bonato2026provisioning} Tommaso Bonato, Amirreza Rastegari, Daniele De Sensi, Timo Schneider, Siyuan Shen, Ales Kubicek, Prabhat Ram, and Torsten Hoefler. \href{https://doi.org/10.1109/SC51908.2026.00057}{\emph{Provisioning Networks for AI Supercomputers: A Trace-Driven Study of Performance Sensitivity at Unprecedented Scale}}. \href{https://spcl.ethz.ch/Publications/index.php?pub=603}{SC}, 852--869, 2026. \href{https://arxiv.org/abs/2610.41700v1}{Preprint v1}. \href{https://github.com/spcl/atlahs}{ATLAHS} and \href{http://storage2.spcl.ethz.ch/traces/ai/}{traces}, accessed November 3, 2026.
\bibitem{nvidianvlink5} Kyle Aubrey and Nick Stam. \href{https://developer.nvidia.com/blog/inside-nvidia-blackwell-ultra-the-chip-powering-the-ai-factory-era/}{\emph{Inside NVIDIA Blackwell Ultra: The Chip Powering the AI Factory Era}}. NVIDIA Technical Blog, August 22, 2025, Table 1.
\bibitem{servingstudio} UW-SyFI. \href{https://huggingface.co/datasets/UW-SyFI/servingstudio-workload/tree/9c64b393b4d5769ffb88d5d74a1f67f6985dea4f}{\emph{ServingStudio Workload Captures}}, revision \texttt{9c64b393}, 2026. Model configurations from \href{https://huggingface.co/zai-org/GLM-5.3-Flash/blob/03eb5366286afd40d2221b1d9c63a6dd1ba4832e/config.json}{Z.ai, GLM-5.3-Flash} and \href{https://huggingface.co/deepseek-ai/DeepSeek-V4.1-Flash/blob/dba1be0a40aa45a94ad051997016db3960a90277/config.json}{DeepSeek-AI, DeepSeek-V4.1-Flash}.
\bibitem{dgxb200} NVIDIA. \href{https://www.nvidia.com/en-us/data-center/dgx-b200/}{\emph{DGX B200}}. System specifications.
\bibitem{cscsalps} CSCS. \href{https://docs.cscs.ch/alps/hardware/}{\emph{Alps Hardware: NVIDIA GH200 GPU Nodes}}. Accessed November 6, 2026.
\bibitem{alpsnic} CSCS. \href{https://www.cscs.ch/computers/alps/}{\emph{Alps}}. Slingshot-11 injection bandwidth per GPU.
\bibitem{gh200datasheet} NVIDIA. \href{https://ycomms.kr/uclick/2024edm/GH200_uclick/grace-hopper-superchip-datasheet.pdf}{\emph{NVIDIA GH200 Grace Hopper Superchip Datasheet}} (mirror). April 2024, p.~4.
\bibitem{deepep} DeepSeek-AI. \href{https://github.com/deepseek-ai/DeepEP/tree/f6aa38fe06cd4a0489e7730365d4e0114970a2f3}{\emph{DeepEP: Expert-Parallel Communication Library}}. Commit \texttt{f6aa38fe}, accessed November 11, 2026.
\newpage
\bibitem{megascale2025} Ruidong Zhu, Ziheng Jiang, Chao Jin, Peng Wu, Cesar A. Stuardo, Dongyang Wang, Xinlei Zhang, Huaping Zhou, Haoran Wei, Yang Cheng, Jianzhe Xiao, Xinyi Zhang, Lingjun Liu, Haibin Lin, Li-Wen Chang, Jianxi Ye, Xiao Yu, Xuanzhe Liu, Xin Jin, and Xin Liu. \href{https://doi.org/10.1145/3718958.3750506}{\emph{MegaScale-Infer: Efficient Mixture-of-Experts Model Serving with Disaggregated Expert Parallelism}}. SIGCOMM, 592--608, 2025.
\bibitem{genzcode} GenZ contributors. \emph{GenZ-LLM-Analyzer}. \href{https://github.com/astra-sim/GenZ-LLM-Analyzer/blob/091bdd0a2777dfe4d405a8fcdd91c8f12b474bf3/GenZ/collective_times.py#L55-L82}{Scalar all-to-all model in \texttt{collective\_times.py}, lines 55--82}, revision \texttt{091bdd0a}.
\bibitem{ncuroof} NVIDIA. \href{https://docs.nvidia.com/nsight-compute/ProfilingGuide/index.html#roofline-charts}{\emph{Nsight Compute Profiling Guide: Roofline Charts}}. Sections 2.9.1--2.9.2, accessed November 16, 2026.
\bibitem{li2026onesided} Bo Li, Chulian Zhang, Or Biri, Anthony Chang, Anton Korzh, Noam Duvdevani, XingFei Xi, Daniel Stokes, Zhenhuan Chen, Ludwig Schneider, Artem Y. Polyakov, Julien Demouth, and Chandler Zhou. \emph{One-Sided Expert-Parallel All-to-All for Mixture-of-Experts Inference over NVLink}. \href{https://arxiv.org/html/2611.13188v1}{arXiv:2611.13188v1}, 2026.
\bibitem{hgxb300} NVIDIA. \href{https://resources.nvidia.com/en-us-gpu-resources/blackwell-ultra-datasheet}{\emph{NVIDIA Blackwell Ultra Datasheet}}. HGX B300 specifications, p.~5.
\bibitem{lina} Jiamin Li, Yimin Jiang, Yibo Zhu, Cong Wang, and Hong Xu. \href{https://www.usenix.org/conference/atc23/presentation/li-jiamin}{\emph{Accelerating Distributed MoE Training and Inference with Lina}}. USENIX ATC, 945--959, 2023.
\bibitem{collectivex} SemiAnalysis. \emph{InferenceX CollectiveX: Expert-Parallel Dispatch and Combine}. \href{https://inferencex.semianalysis.com/api/v1/collectivex/runs/1794738652?version=1}{Run 1794738652}, November 15, 2026. \href{https://github.com/SemiAnalysisAI/InferenceX/tree/00ba3887be718a0431a674b0f29ed140ca50fa2e/collectivex}{Benchmark} and \href{https://github.com/deepseek-ai/DeepEP/tree/01dc3aaac82068020353dce2c302e38153c0bfaa}{DeepEP kernels}.
\bibitem{collectivex-finalize} SemiAnalysis. \href{https://github.com/SemiAnalysisAI/InferenceX/pull/4882}{\emph{CollectiveX: Charge vLLM's Finalize Copy in DeepEP V2 and UCCL-EP Combine}}. PR 4882, November 7, 2026. \href{https://github.com/SemiAnalysisAI/InferenceX/blob/76f673065c8575d92c679327eaceb497d1c82b11/collectivex/configs/sweep.json}{Sweep}, \href{https://github.com/SemiAnalysisAI/InferenceX/blob/76f673065c8575d92c679327eaceb497d1c82b11/collectivex/bench/routing.py}{routing generator} and \href{https://github.com/vllm-project/vllm/blob/5df63a7203cdb9328d824a27b682e77c7b9928be/vllm/model_executor/layers/fused_moe/prepare_finalize/deepep_v2.py#L475-L497}{vLLM v0.32.0 output path}.
\bibitem{checconi2022ridgeline} Fabio Checconi, Jesmin Jahan Tithi, and Fabrizio Petrini. \emph{Ridgeline: A 2D Roofline Model for Distributed Systems}. \href{https://arxiv.org/abs/2209.01368v1}{arXiv:2209.01368v1}, 2022.
\bibitem{luo2025occult} Shuqing Luo, Pingzhi Li, Jie Peng, Yang Zhao, Yu Cao, Yu Cheng, and Tianlong Chen. \href{https://proceedings.mlr.press/v267/luo25f.html}{\emph{Occult: Optimizing Collaborative Communications across Experts for Accelerated Parallel MoE Training and Inference}}. ICML, PMLR 267, 41235--41253, 2025.
\bibitem{lei2026fast} Yiran Lei, Dongjoo Lee, Liangyu Zhao, Daniar Kurniawan, Chanmyeong Kim, Heetaek Jeong, Changsu Kim, Hyeonseong Choi, Liangcheng Yu, Arvind Krishnamurthy, Justine Sherry, and Eriko Nurvitadhi. \href{https://www.usenix.org/conference/nsdi26/presentation/lei-yiran}{\emph{FAST: An Efficient Scheduler for All-to-All GPU Communication}}. USENIX NSDI, 2515--2531, 2026.
\bibitem{liu2026afd} Guowei Liu, Hongming Li, Yaning Guo, Yongxi Lyu, Mo Zhou, Yi Liu, Zhaogeng Li, and Yanpeng Wang. \emph{Revealing the Challenges of Attention-FFN Disaggregation for Modern MoE Models and Hardware Systems}. \href{https://arxiv.org/abs/2602.09721v1}{arXiv:2602.09721v1}, 2026.
\bibitem{tan2026placemoe} Zhiqiang Tan, Maoxin Wang, Wenxiang Lin, Sijie Wang, Qiang Wang, Shaohuai Shi, and Bo Li. \emph{Accelerating MoE Training through Expert Placement and Replica Coordination}. \href{https://arxiv.org/abs/2610.14798v1}{arXiv:2610.14798v1}, 2026.
\bibitem{mo2026tilesight} Zhiwen Mo, Yu Cheng, Lei Wang, Zhengju Tang, Lei Xu, Guoyu Li, Yuqi Dong, Lingxiao Ma, Yuqing Xia, Jilong Xue, Fan Yang, Luo Mai, Zhi Yang, Wayne Luk, and Hongxiang Fan. \emph{TileSight: A First-Principles Tile-Centric Analytical GPU Performance Model from Cores to Clusters}. \href{https://arxiv.org/abs/2607.22432v1}{arXiv:2607.22432v1}, 2026.
\bibitem{ding2026overlap} Chutong Ding, Kaixuan Zhang, Luping Wang, Shiyou Qian, Jian Cao, Cheng Huang, Guodong Yang, and Liping Zhang. \emph{OverlapAdvisor: Modeling and Adapting Computation-Communication Overlap for Distributed MoE Serving}. \href{https://arxiv.org/abs/2611.11857v1}{arXiv:2611.11857v1}, 2026.
\end{thebibliography}
